# Significant New Applications of AlGaN/Sapphire UV-A/UV-B/UV-C Photonic-and-Optoelectronic Integrated Circuit Chips

Richard Soref

*Engineering Department, University of Massachusetts at Boston, Boston, MA 02125 USA*

**Abstract:** This paper proposes and analyzes significant new applications of AlGaN/sapphire photonic integrated circuits (PICs) and optoelectronic integrated chips that operate within the UV wavelength range that extends from 210 nm to 400 nm. AlGaN UV LEDs and photodetectors are already commercial, and UV laser diodes, AlN electro-optic modulators and nonlinear optical devices have been demonstrated experimentally. Also, the work that is underway at several laboratories to reduce the UV-C propagation loss of AlN waveguides suggests that low loss can be achieved by employing the thin-film starting material of annealed, low-defect wurtzite AlN formed on c-plane (0001)-oriented sapphire. Assuming that low loss results are obtained, this paper details that the AlGaN/sapphire PICs become, to our knowledge, the only platform that can emit, guide, modulate, wavelength-convert and detect light on one chip from about 210 to 400 nm. That combination opens applications that silicon, silicon nitride and alumina photonics cannot reach alone. This paper identifies ten significant opportunities in four areas: (1) Communications**:** solar-blind, non-line-of-sight UV-C networking; optical wireless links that also disinfect; (2) Computing and quantum: quantum frequency conversion; denser optical computing; (3) Timing and navigation: chip-scale UV optical atomic clock; (4) Other areas: harsh-environment photonics; medical light delivery; on-chip photochemistry; tools for chip manufacture and data storage; self-testing point-of-use water treatment. Also proposed in the paper is a practical route to optoelectronic integration, consisting of tiny electronic IC chiplets bonded to the sapphire and wired to active photonics by metal traces.

## 1. INTRODUCTION

A new on-chip “self-complete” UV-A/B/C AlGaN/sapphire platform is proposed here [1]–[6]. When fully realized, this platform will present significant application opportunities, ten of which are detailed in this paper. After comparing and contrasting these ten, we have concluded that the AlGaN platform is decisive in: (1) Solar-blind UV-C networking transceivers—Native UV-C emitters and detectors with no daylight background; (2) Self-testing point-of-use water treatment—UV-C sensing, disinfection and dose confirmation on one chip; (3) Chip-scale UV optical clocks—UV clock transitions, nonlinear frequency combs and integrated detection. The paper is organized into ten Sections and an Appendix: AlGaN advantages; communications; computing and quantum applications; timing, navigation and other areas; prioritization; the enabling-technology roadmap; optoelectronic integration via chiplets; risks and caveats; and conclusions. The Appendix describes the proposed annealed AlN template.

## 2. THE ADVANTAGES OF AlGaN ON SAPPHIRE

Competing UV platforms each match one AlGaN advantage. Alumina and hafnia guide UV light at low loss [7], [8], and silicon nitride is mature in the visible. None of them emits, detects or converts UV light natively. AlGaN on sapphire combines six advantages. The six advantages of the AlGaN/AlN PIC on sapphire platform—that no competing platform combines are: (1) Native UV emitters and detectors—AlGaN is already the industrial material for UV-C LEDs and solar-blind photodiodes [2], [3]. Sources, waveguides and detectors can share one epitaxial stack, with no hybrid bonding of UV parts; (2) The solar-blind band—Below about 280 nm the upper atmosphere absorbs sunlight, so ground-level detectors see almost no daylight background [9]; (3) Nonlinear and electro-optic AlN—AlN is transparent above about 200 nm and free of two-photon absorption above 400 nm [4], [5]. Its second-order nonlinearity, electro-optic effect and piezoelectricity sit in the same film [10]; (4) Short wavelength—Device size and focal spot scale with $\lambda/n$. Rayleigh scattering in air grows steeply at short wavelength, which helps links that avoid line of sight; (5) Rugged materials—Wide-bandgap nitrides on sapphire tolerate high temperature, radiation and high optical power; (6) Energetic photons—At about 3–6 eV per photon, UV light breaks chemical bonds, drives photochemistry and frees electrons from photocathodes.

The applications proposed here sit across all three UV bands, as is illustrated in Fig. 1. Most need several wavelengths on one chip, which AlGaN reaches by changing its aluminum fraction [2].

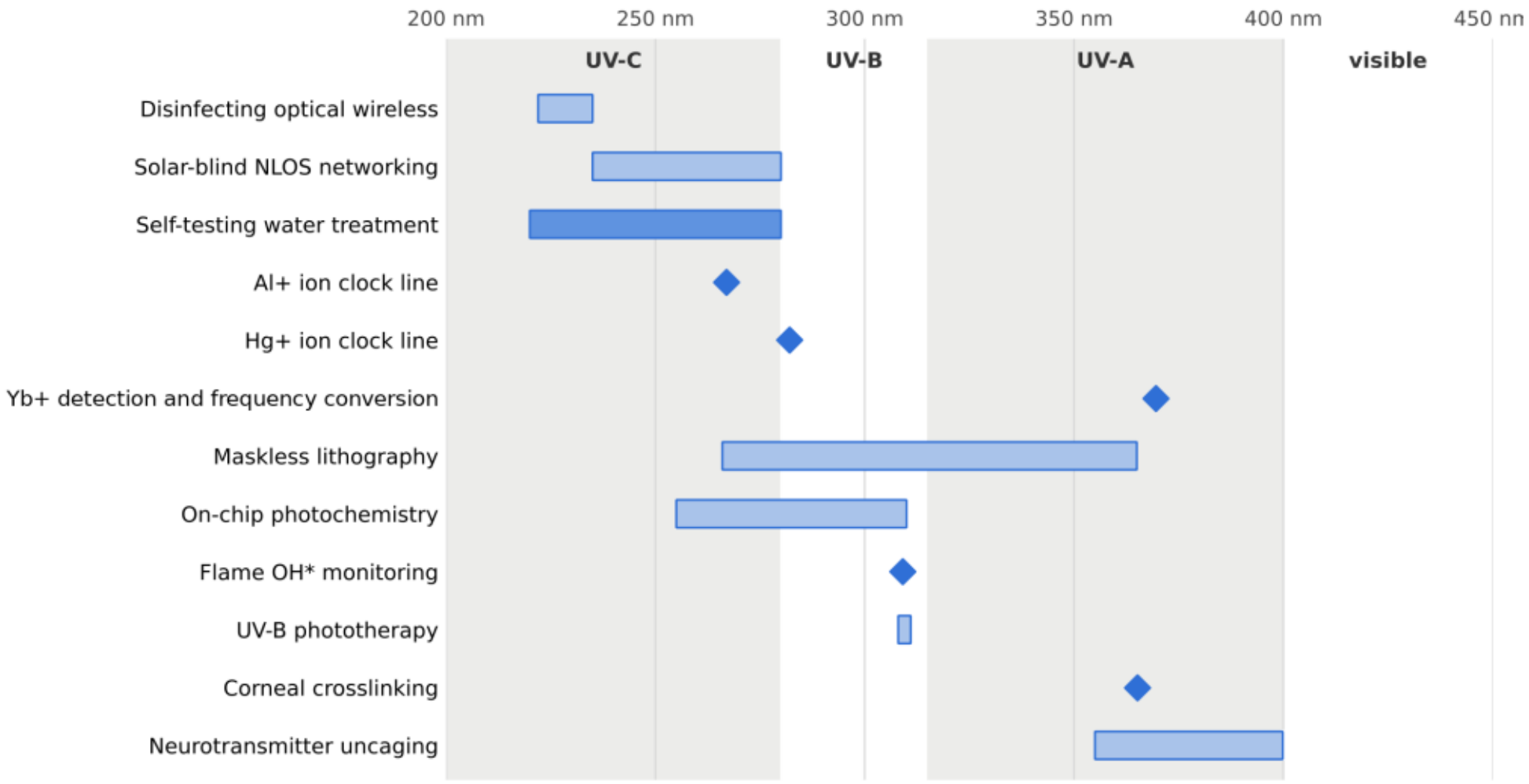

**Fig.1.** Operating wavelengths of the proposed applications across the UV-C (200–280 nm), UV-B (280–315 nm) and UV-A (315–400 nm) bands; a diamond marks a single line and a bar a range.

# 3. COMMUNICATIONS APPLICATIONS

## 3.A. Solar-blind, non-line-of-sight UV-C networking

UV-C optical wireless links need no precise aiming and suffer no daylight interference. Ultraviolet-C scatters strongly in air, which suits links that do not need a line of sight, and its band is solar-blind [11]. Fig. 2 shows schematically the geometry.

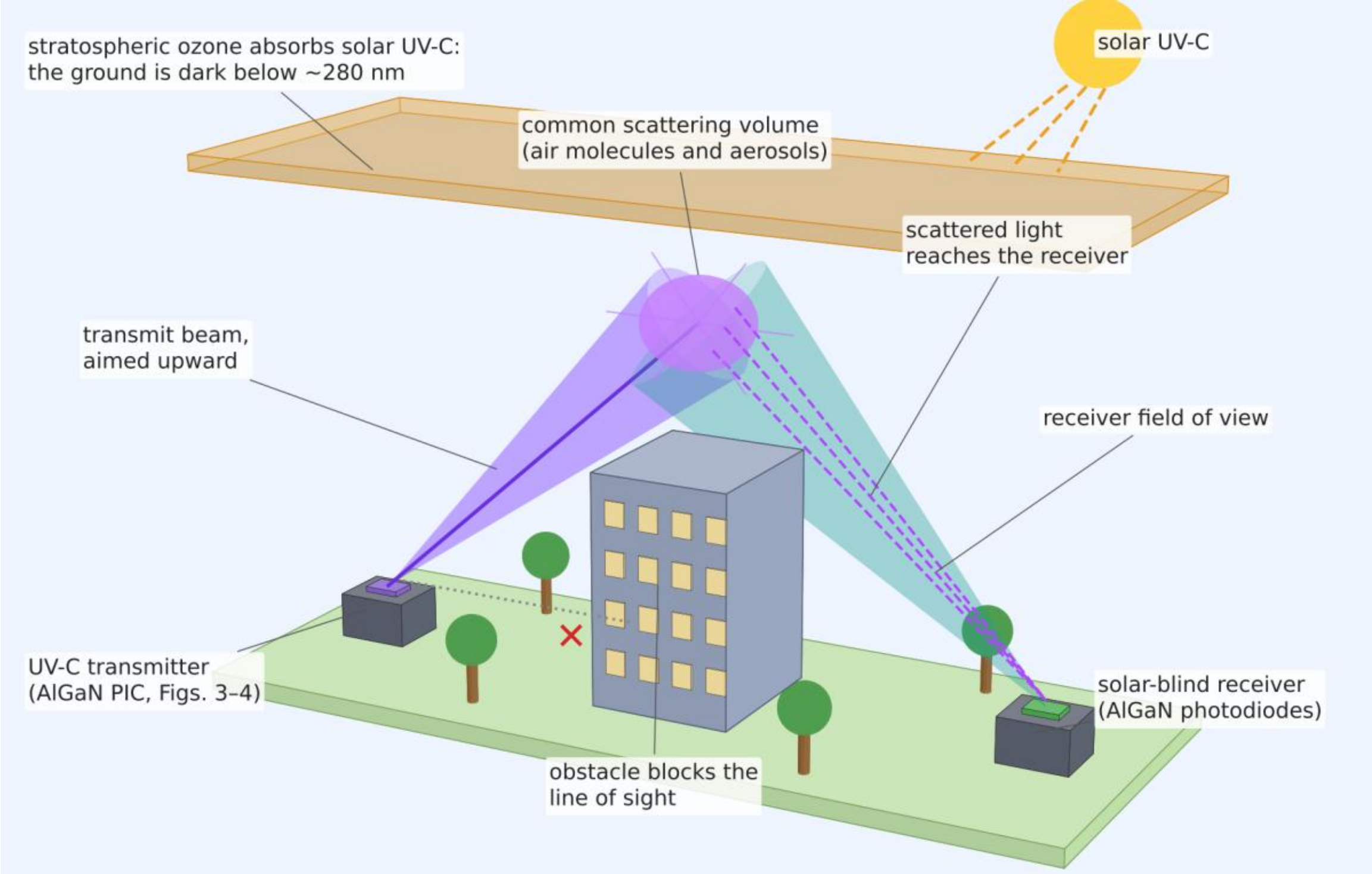

**Fig. 2.** Non-line-of-sight UV-C link, in 3D perspective: transmitter and receiver both look at a shared volume of air, which scatters light over an obstacle. Solar UV-C is absorbed in the stratosphere, so the receiver sees an almost dark background.

The status of this field today is that discrete AlGaN LEDs at 235 and 255 nm have carried gigabit-per-second data over distances up to 30 meters [11]. Far-UVC micro-LEDs at 235 nm reached 1.5 Gb/s over a 30 cm direct path [12]. All of this uses separate LEDs, lenses and photodiodes.

As per Fig. 3, an optimum embodiment of this wireless link is a PIC with four wavelength channels and the following three features: (1) Wavelength channels—Several AlGaN compositions on one die give several UV-C colors, each a separate data channel on one link. (2) Beam steering—A phased emitter array points the beam at the best scattering volume and adapts as terminals move. (3) Matched receivers—Solar-blind detectors with wavelength filters on the same die, so transmitter and receiver are one part. Fig. 4 shows the complete chip in 3D perspective.

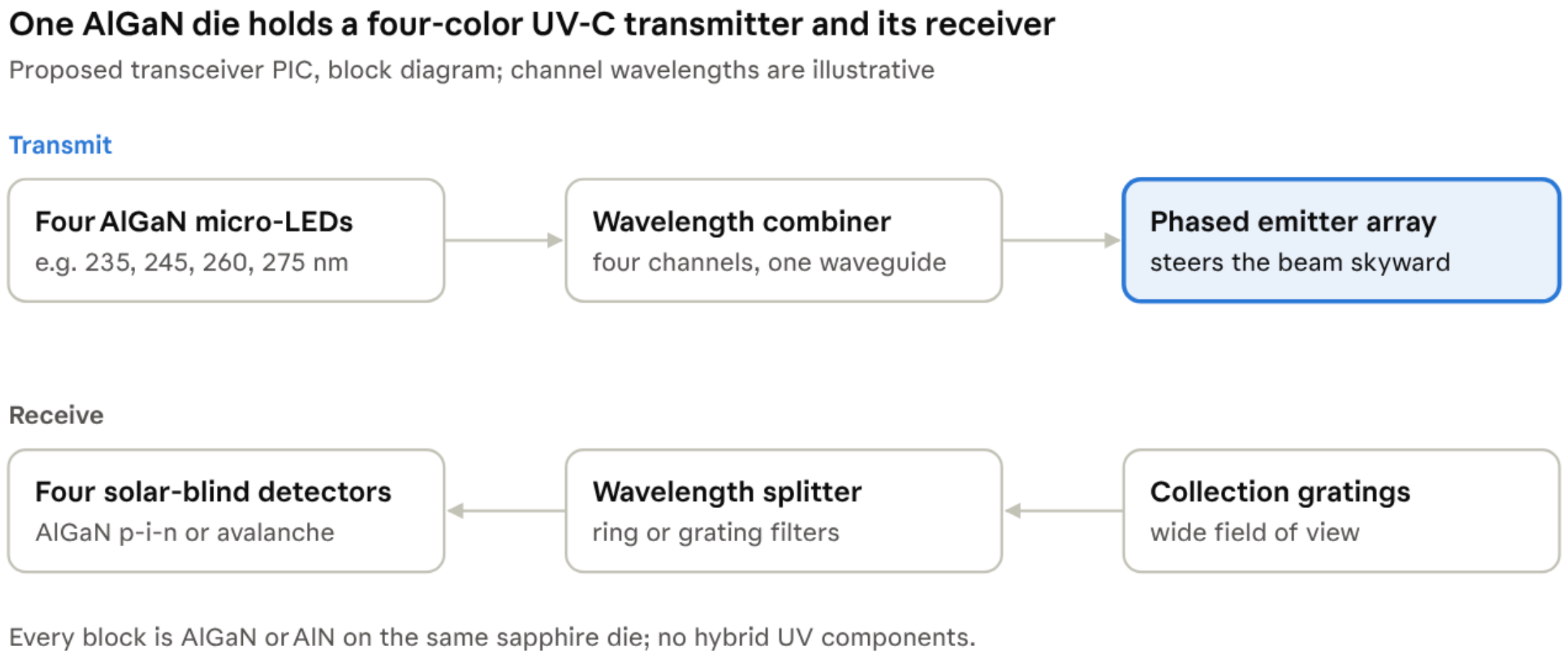

**Fig. 3.** Proposed UV-C transceiver PIC: four micro-LED channels are combined and steered on transmit; on receive, light is collected, split by wavelength and detected by solar-blind AlGaN photodiodes.

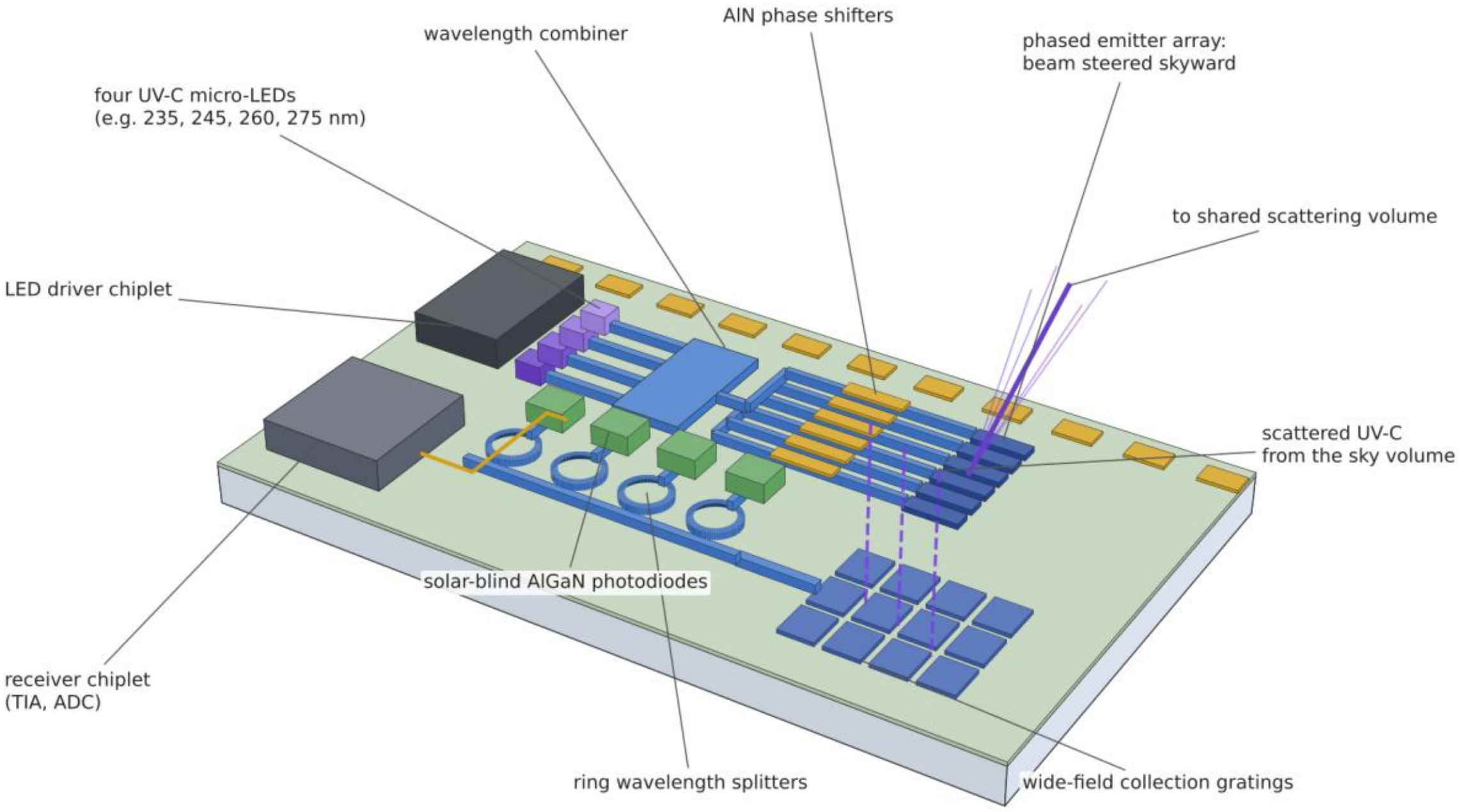

**Fig. 4.** 3D perspective of the proposed solar-blind UV-C transceiver chip (schematic). Four UV-C micro-LEDs feed a wavelength combiner and an AlN phased emitter array that steers the beam into a shared scattering volume; scattered light returns to wide-field collection gratings, ring filters split the wavelengths, and solar-blind AlGaN photodiodes feed a receiver chiplet.

We can describe the key aspects of these transceivers as: (1) Uses—Drone swarms and vehicle convoys that must keep radio silence; ships in formation; factory floors and mines where radio is crowded or blocked; (2) Security—Oxygen and ozone absorb UV-C, so the signal fades with distance faster than visible or radio signals. That self-limiting range makes interception from afar difficult. This follows from basic atmospheric physics [9]; it is an inference here, not a result demonstrated in the cited work; (3) Limit—Path loss in scattering links is high, so range is short and data rates fall with distance. The PIC helps with power, steering and parallel channels, but it does not change the atmosphere.

## 3.B. Optical wireless that also disinfects

Far-UVC light near 222–235 nm is strongly absorbed in the outer, non-living layers of skin, and is considered suited to use near people [13]. The same emitter that inactivates airborne pathogens can therefore carry data. Here are the details: (1) Concept—Ceiling far-UVC PICs in hospital wards, aircraft cabins and clean rooms disinfect the air and provide a data downlink to badges, monitors and robots, where radio is restricted or crowded; (2) What the PIC adds—Beam shaping that keeps exposure inside safety limits while aiming data at receivers, plus on-chip power monitoring; (3) Caveats—Exposure limits must be met continuously, and far-UVC lamps can form ozone indoors [14], so ventilation matters.

# 4. COMPUTING AND QUANTUM APPLICATIONS

## 4.A. Quantum light sources and frequency converters

AlN's second-order nonlinearity already produces photon pairs on chip: an AlN microring generated correlated pairs at MHz rates [15]. AlGaN microrings have been proposed as sources of UV-to-visible photon pairs suited to ion qubits [16].

The untapped step is frequency conversion. Trapped-ion photons are in the UV, while long-distance quantum networks run on telecom fiber near 1550 nm [17]. Energy conservation fixes the pump: $1/369.5\ \text{nm} - 1/485\ \text{nm} \approx 1/1550\ \text{nm}$, so a pump near 485 nm, in the InGaN range, converts $Yb^{+}$ photons to the telecom band (Fig. 5). The same arithmetic gives a pump near 392 nm for $Be^{+}$ photons at 313 nm. A converter chip placed beside an ion or atom system would let such quantum processors and memories be linked by ordinary fiber: a direct path to modular quantum networks.

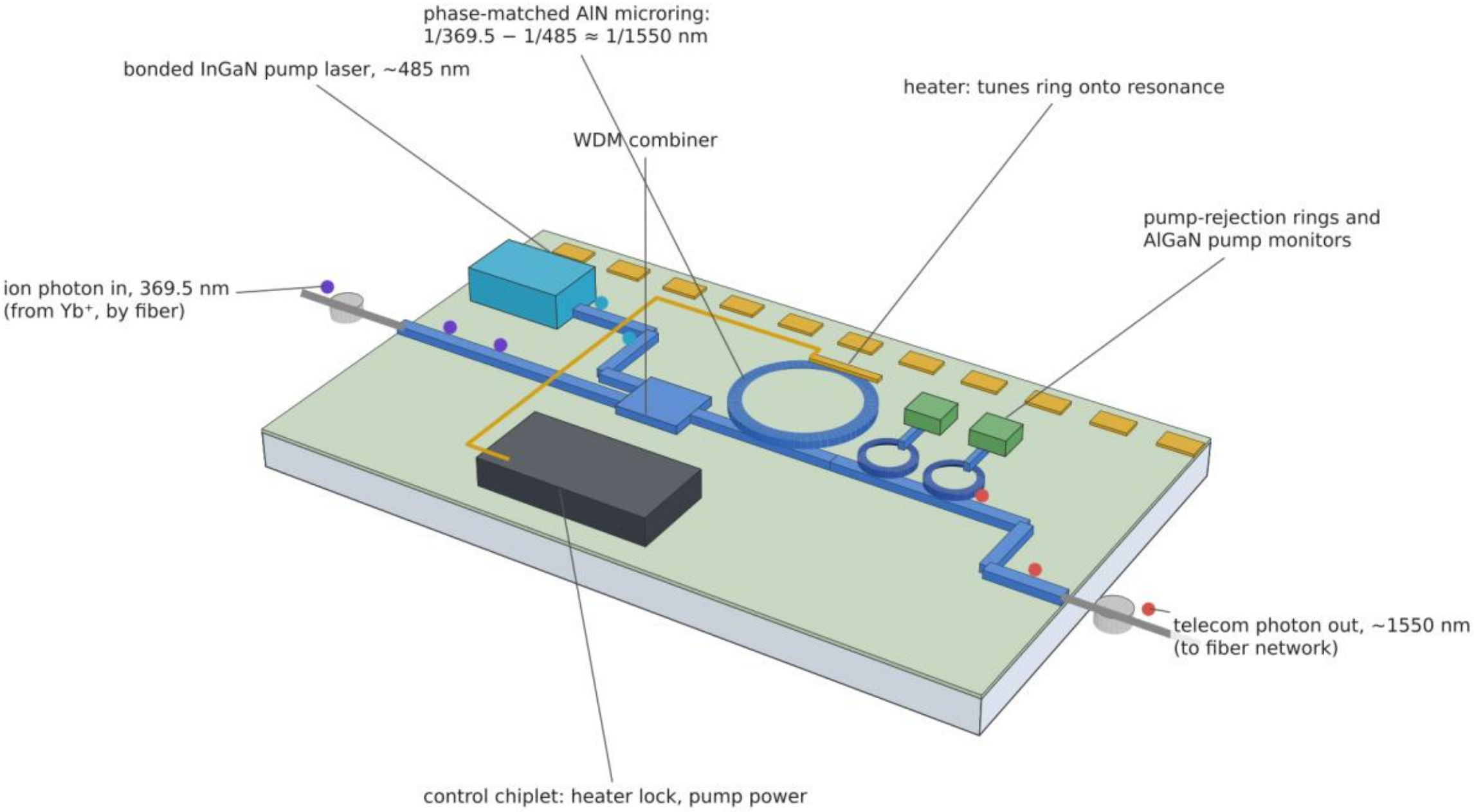

**Fig. 5.** Proposed quantum frequency converter, in 3D perspective: an ion photon at 369.5 nm and a strong InGaN pump near 485 nm mix in a phase-matched AlN microring to give a telecom photon near 1550 nm, which a filter separates from the pump.

## 4.B. Denser optical computing (speculative)

Optical circuit size scales roughly with $\lambda/n$. At 266 nm in AlN, $\lambda/n$ is about 116 nm, against about 445 nm for silicon at 1550 nm (Fig. 6).

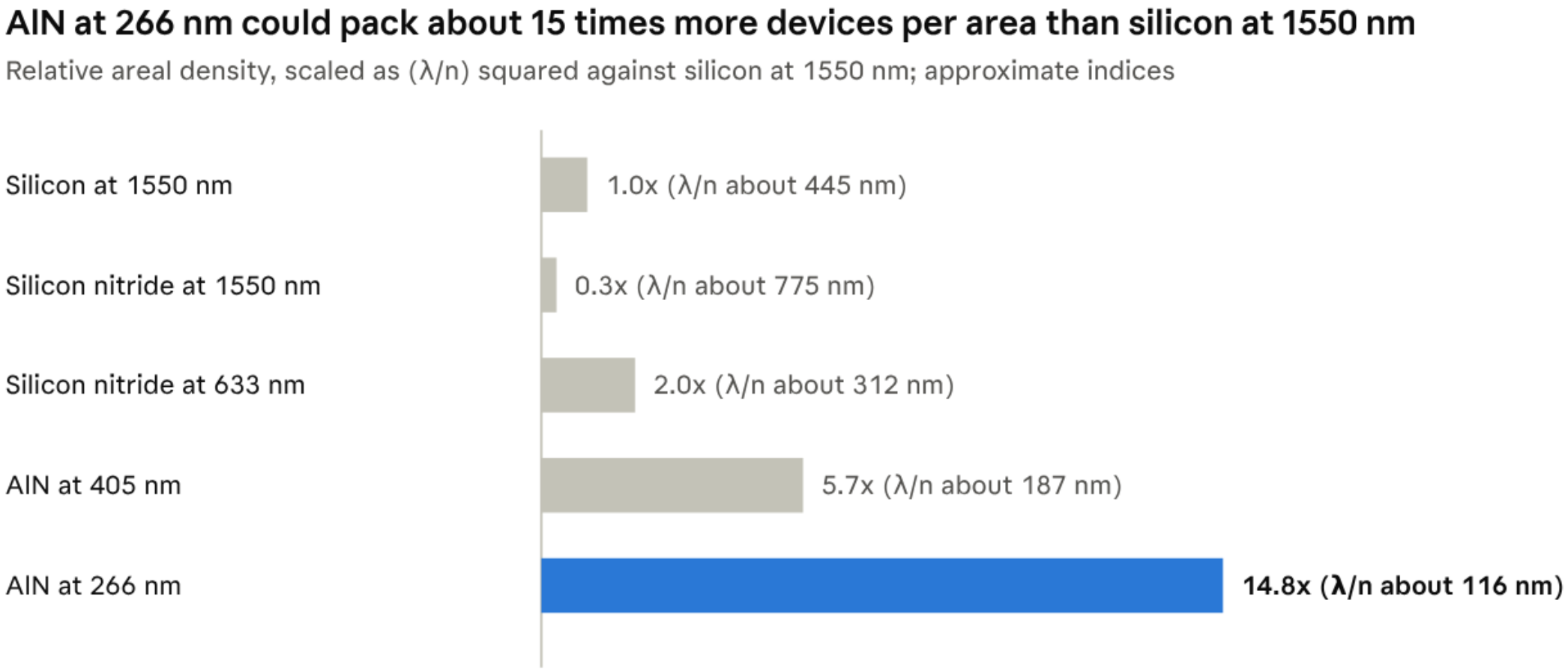

**Fig. 6.** Relative device density, scaled as $(\lambda/n)^2$ against silicon at 1550 nm. AlN at 266 nm reaches about 15×; the comparison ignores loss and modulator size.

If loss, modulator length and detector speed scale too, optical neural networks and on-chip interconnects could pack about fifteen times more components per area [18]. That is a large condition: electro-optical modulators in AlN are weaker than in lithium niobate [19], so modulator length may dominate.

# 5. TIMING, NAVIGATION AND OTHER AREAS

## 5.A. Chip-scale UV optical atomic clocks

The most accurate optical clocks use ion transitions in the UV and blue: $Al^+$ near 267 nm, $Hg^+$ near 282 nm, and $Yb^+$, which is cooled and detected near 369.5 nm and has clock transitions at 435.5 and 467 nm [20], [21]. Today these clocks fill optical tables. An AlGaN/sapphire chip could hold the laser delivery, modulators, detection and frequency comb [22], [23] (Figs. 7 and 8).

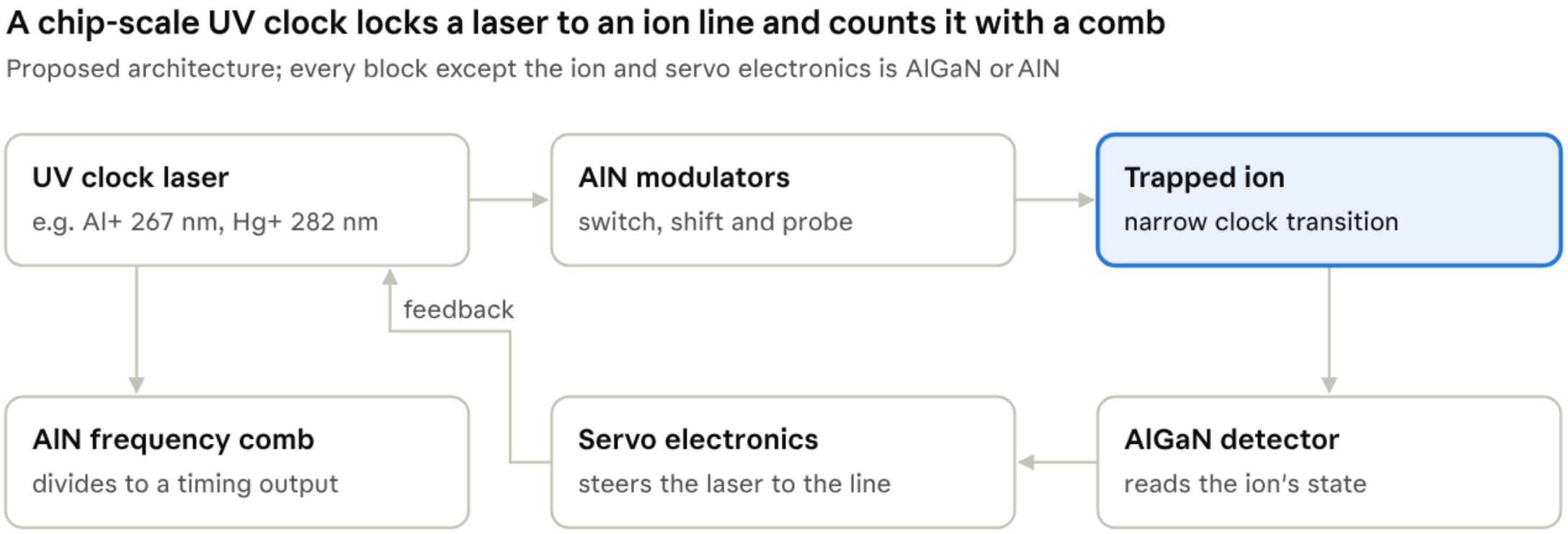

**Fig. 7.** Proposed chip-scale UV clock: AlN modulators probe the ion's clock transition, an AlGaN detector reads the result, a servo steers the laser onto the line, and an AlN frequency comb divides the optical frequency down to a usable timing signal.

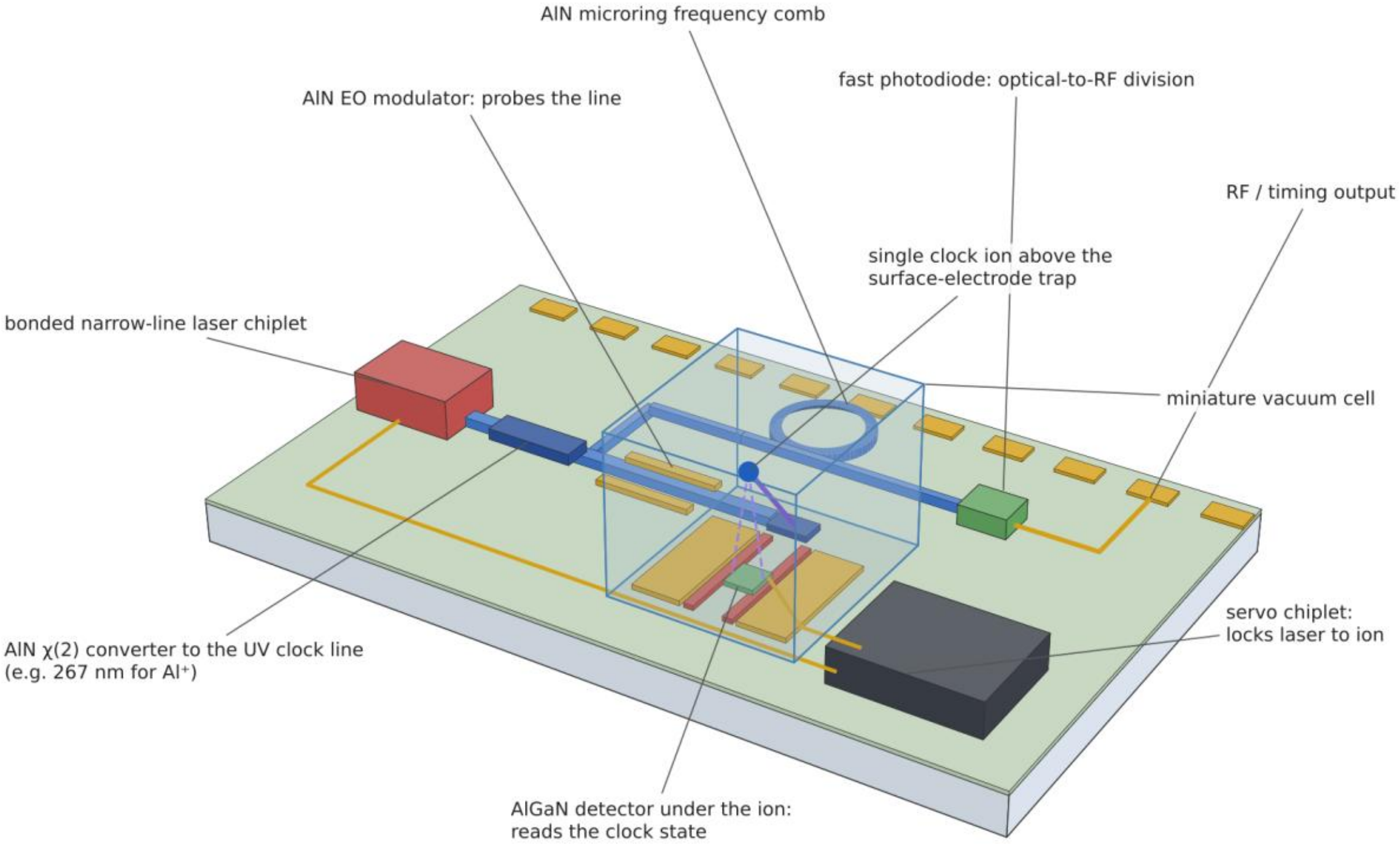

**Fig. 8.** 3D perspective of the proposed chip-scale UV clock (schematic). A bonded narrow-line laser is converted to the clock wavelength in AlN, probed through an AlN modulator and focused by a grating onto a single ion held above a surface-electrode trap in a miniature vacuum cell. An AlGaN detector under the ion reads the clock state, a servo chiplet locks the laser to the ion, and an AlN microring comb with a fast photodiode divides the optical frequency down to an RF output.

Such clocking matters because portable optical clocks would support navigation where GPS is jammed or unavailable, secure network timing, and geodesy. The chip uses the same ingredients as the frequency converter in Section 4.A, namely UV delivery and $\chi(2)$ conversion in AlN, so the two programs share development.

## 5.B. Harsh-environment photonics

Wide-bandgap nitrides on sapphire tolerate conditions where silicon photonics fails [3] (Table I).

**TABLE I.** Harsh-environment applications of AlGaN/sapphire photonics.

| Environment | Proposed use | AlGaN feature used |
| --- | --- | --- |
| Jet engines and gas turbines | Monitor UV flame emission, such as OH* near 309 nm, to control combustion | High temperature; solar-blind detection |
| Geothermal and oil wells | Downhole chemical and temperature sensing | High temperature; chemically inert sapphire |
| Nuclear plants and spacecraft | Radiation-tolerant optical links and sensors | Radiation hardness of wide-bandgap nitrides |
| Planetary landers (e.g. Venus) | Atmospheric chemistry sensing at extreme temperature | High temperature; UV absorption of sulfur gases [24] |

## 5.C. Medical light delivery

Phototherapy and photomedicine use precise UV doses, today from lamps and fibers. A PIC can shape, monitor and limit that dose on the device itself (Fig. 9). These medical formats are: (1) UV-B phototherapy patches near 308–311 nm for psoriasis and vitiligo, with on-chip dose monitoring; (2) Self-disinfecting catheters that guide UV-C along the lumen wall to suppress line infections, while keeping light away from tissue; (3) Corneal crosslinking at 365 nm with riboflavin, with patterned, closed-loop dose control [25]; (4) Neuroscience probes that release caged neurotransmitters with UV-A light at single-cell scale. Each needs regulatory safety work; the PIC's value is precise, measured dose in a small device.

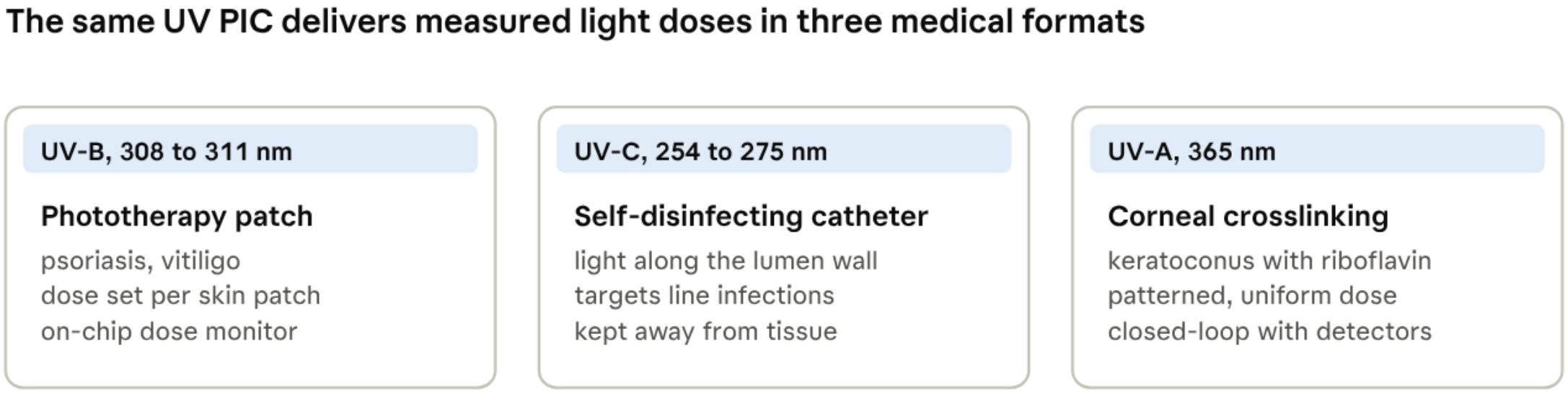

**Fig. 9.** Three of the four medical formats of Section 5.C for one UV PIC technology: a UV-B phototherapy patch, a UV-C self-disinfecting catheter, and a UV-A corneal crosslinking source.

## 5.D. On-chip photochemistry

UV-C and UV-B photons break chemical bonds and drive photoreactions [26]. Microreactors with waveguide-fed light could deliver a precise dose to each channel for pharmaceutical synthesis, for degradation of water micropollutants, or for photolysis-based sample preparation ahead of a sensor. This is an extrapolation from the platform's physics, not a demonstrated AlGaN result.

## 5.E. Tools for chip manufacture and storage

We can describe these new applications as (1) Maskless lithography—Addressable UV micro-LED arrays combined with on-chip interference optics could write periodic patterns below 100 nm without masks; (2) Multi-beam electron lithography—UV-C PICs could drive arrays of photocathodes, each releasing its own electron beam; (3) Optical data storage—Moving from Blu-ray's 405 nm to 266 nm raises areal density by $(405/266)^2 \approx 2.3\times$.

## 5.F. Self-testing point-of-use water treatment

UV-C LEDs are replacing mercury lamps in drinking-water disinfection because they are small, rugged and mercury-free, which suits point-of-use devices [27]. Water quality is already monitored in the same band: absorbance at 254 nm (UV254) is the standard proxy for dissolved organic carbon, and nitrate absorbs near 220 nm [28], [29]. Today, sensing, treatment and dose verification are separate boxes. An AlGaN/sapphire chip that forms the floor of a small flow cell can do all three on one die (Fig. 10).

The chip has three zones. (1) Sense—AlGaN probe LEDs at 254 and 220 nm and AlGaN photodiodes measure the absorbance and UV transmittance of the incoming water; (2) Treat—an array of 265–275 nm UV-C LEDs [2] disinfects the flow, with its power set by the measured transmittance, so turbid water receives a higher dose and clear water saves energy; (3) Confirm—downstream photodiodes verify the delivered dose, and a controller chiplet (Section 8) closes the loop, logs data and raises an alarm. Simple photodiode monitoring already works: reverse-biased UV LEDs used as photometers tracked a 275 nm LED strip to within 1% of a calibrated spectroradiometer [30].

Uses include household taps, solar-powered rural and disaster-relief water points, aircraft and vehicles, and clinics. The AlGaN advantages used are native UV-C emitters and detectors, ruggedness at high UV power, and energetic photons that damage microbial DNA (advantages 1, 5 and 6). The main risks are fouling of the chip window, UV-C LED ageing, and the regulatory validation that drinking-water devices require.

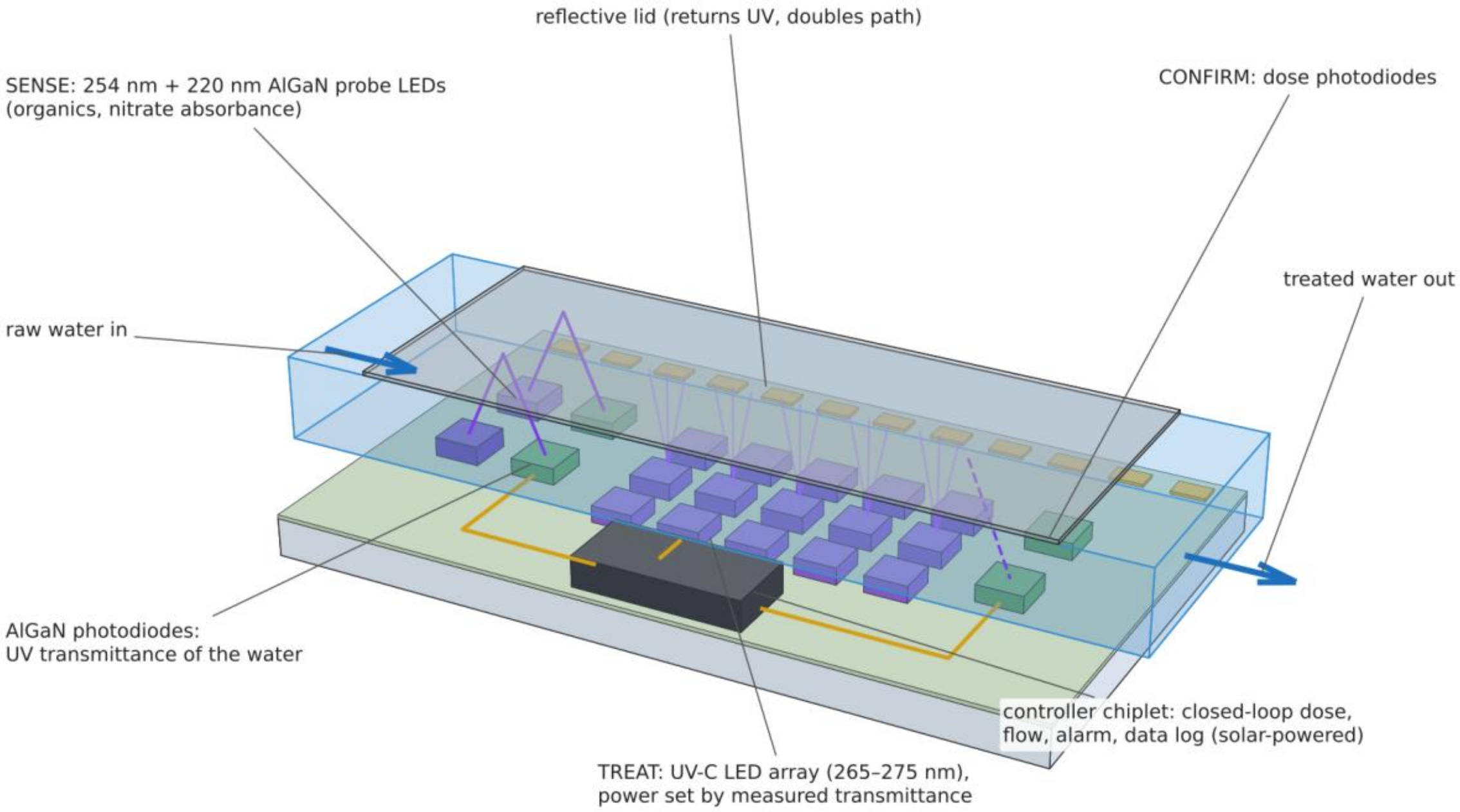

**Fig. 10.** Proposed self-testing point-of-use water chip. AlGaN probe LEDs and photodiodes sense UV254/UV220 absorbance upstream, a UV-C LED array disinfects the flow at a dose set by the measured transmittance, and downstream photodiodes confirm the dose under a reflective lid; a controller chiplet closes the loop.

## 6. PRIORITIZATION OF R&D EFFORTS

The chip-scale UV optical clock is the largest long-range prize and needs the most supporting technology. Self-testing water treatment and UV-C networking combine high impact with medium-to-high readiness, and UV-C networking is the nearest to market (Fig. 11 and Table II). In Fig. 11 and Tables II–IV the ten applications are labeled A–J: A, solar-blind UV-C networking (Section 3.A); B, disinfecting optical wireless (3.B); C, self-testing water treatment (5.F); D, quantum frequency conversion (4.A); E, dense optical computing (4.B); F, chip-making tools (5.E); G, chip-scale UV clock (5.A); H, harsh-environment photonics (5.B); I, medical light delivery (5.C); J, on-chip photochemistry (5.D).

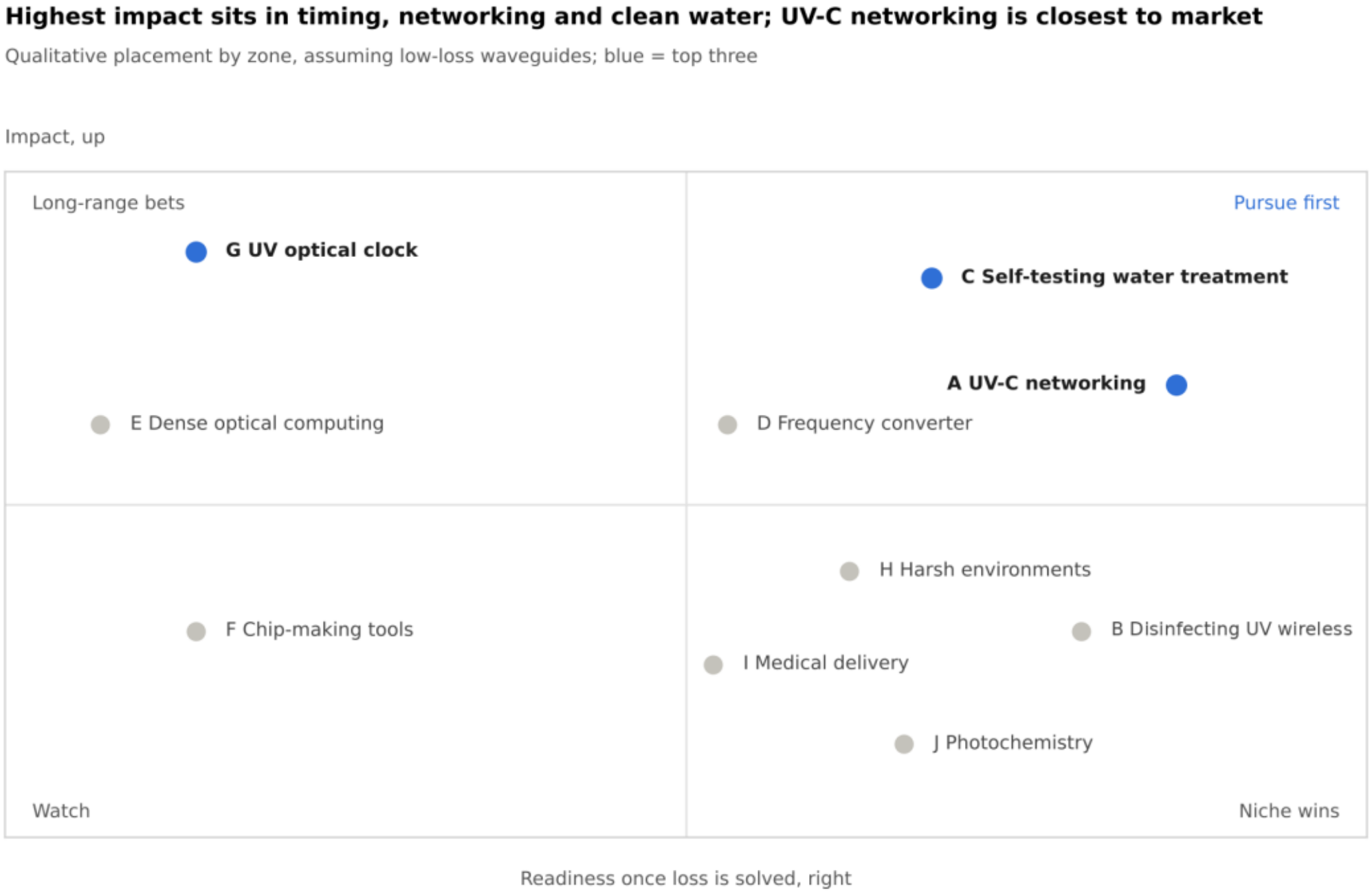

**Fig. 11.** Impact against readiness for the ten applications, assuming low-loss waveguides. The top three are in blue. These are estimates.

**TABLE II.** Advantages used, impact, readiness and first demonstrator for the ten applications.

| Application | Advantages used (Sec. 2) | Impact | Readiness | First demonstrator |
| --- | --- | --- | --- | --- |
| A. Solar-blind UV-C networking | 1, 2, 4 | High | Medium to high | Four-channel UV-C link around an obstacle |
| C. Self-testing water treatment | 1, 5, 6 | High | Medium to high | Flow-cell chip that measures UV254/UV220 transmittance, sets the UV-C LED dose and confirms it downstream |
| G. Chip-scale UV clock | 1, 3 | High | Low | On-chip UV delivery, modulation and detection for one ion |
| D. Quantum frequency conversion | 3 | High | Medium | 369.5 nm to telecom conversion, with classical light first |

| Application | Advantages used (Sec. 2) | Impact | Readiness | First demonstrator |
| --- | --- | --- | --- | --- |
| H. Harsh-environment photonics | 2, 5 | Medium | Medium | Flame OH* sensor in a turbine test rig |
| B. Disinfecting optical wireless | 1, 2, 6 | Medium | Medium | Far-UVC data downlink in a ventilated test room |
| I. Medical light delivery | 1 | Medium | Medium | UV-B patch with on-chip dose monitor |
| E. Dense optical computing | 3, 4 | High if it scales | Low | Small UV interferometer mesh with on-chip detectors |
| F. Chip-making tools | 4, 6 | Medium | Low | On-chip UV interference lithography |
| J. On-chip photochemistry | 6 | Low to medium | Medium (unproven) | Waveguide-lit UV-C microreactor |

# 7. ENABLING-TECHNOLOGY ROADMAP

Low-loss waveguides (see the Appendix) are the foundation, but four building blocks sit between them and the applications (Fig. 12). The UV photon detector is needed by almost every application, so it is the best next investment after waveguide loss. The needed building blocks are: (1) UV photon detectors—Solar-blind AlGaN photodiodes exist commercially; on-chip, waveguide-coupled avalanche or single-photon versions are the gap. Needed by networking, water treatment, clocks and sensing; (2) Electro-optical AlN modulators—AlN's electro-optical coefficient is modest, about $r_{33} = 1$ pm/V in sputtered films [10], so modulators are long or need resonant enhancement. Needed by beam steering in UV-C networking, by clocks and by optical computing meshes; (3) $\chi(2)$ frequency converters—Phase matching in the UV needs modal or polarity-inverted designs; AlGaN/AlN heterostructures are being explored for this [31]. Needed by quantum conversion and clocks; (4) Integrated UV sources—UV-C micro-LEDs are mature; on-chip UV-C laser diodes coupled into waveguides are early-stage [32]. Narrow-line UV lasers for ion clocks may come first from InGaN lasers doubled in AlN. A possible development time line would be Year 1: waveguide-coupled solar-blind detectors, a UV-C networking demonstrator and a self-testing water flow-cell chip. Year 2: AlN modulators and $\chi(2)$ conversion of visible light. Year 3: a UV clock subsystem with on-chip modulation and detection.

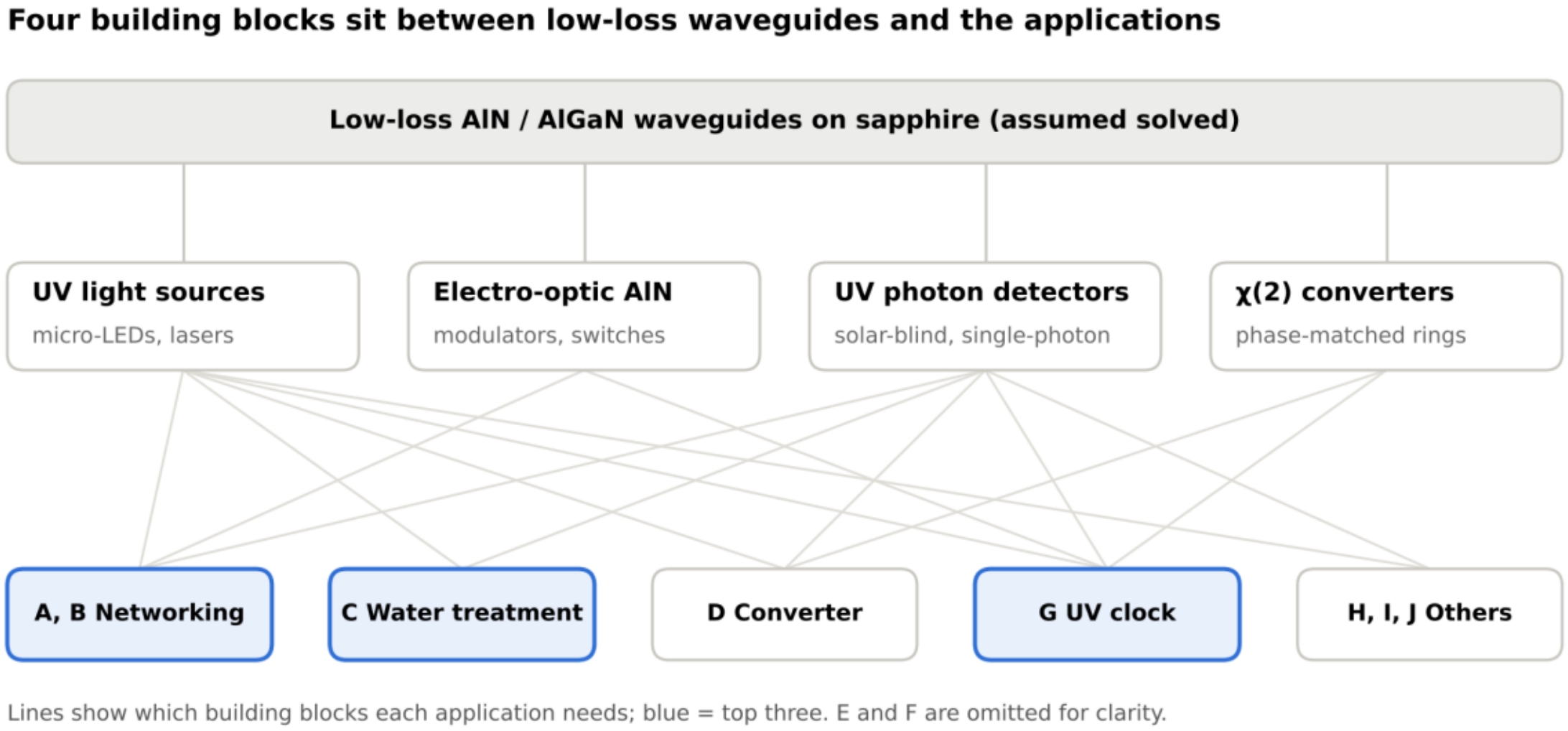

**Fig. 12.** Building blocks between low-loss waveguides and the applications. UV detectors feed all five application groups shown: networking (A, B), water treatment (C), frequency conversion (D), clocks (G) and the remaining applications (H, I, J).

## 8. OPTOELECTRONIC INTEGRATION WITH CHIPLETS BONDED TO SAPPHIRE

Photonics alone does not make a working system: every LED needs a driver, every detector an amplifier, every modulator a voltage source and every servo loop a processor. This section proposes a hybrid architecture in which tiny electronic chiplets are bonded directly onto the sapphire beside the AlGaN photonics, and lithographically patterned metal traces on the sapphire connect each chiplet to the active photonic devices it serves [33] (Fig. 13). The result is a complete optoelectronic microsystem on one sapphire die, without wire bonds or a separate electronics board.

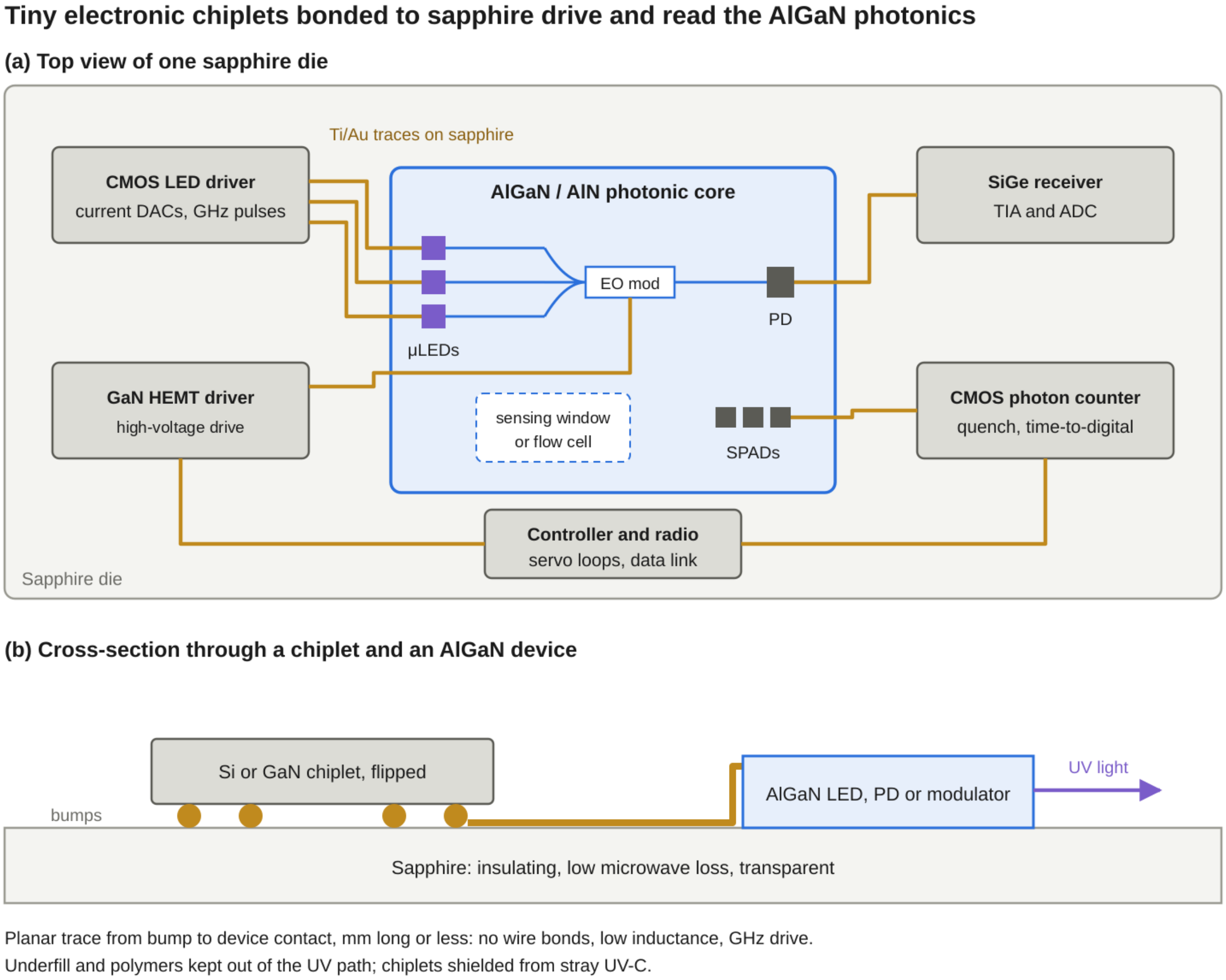

**Fig. 13.** Proposed chiplet-on-sapphire optoelectronic integration. (a) Top view: CMOS, SiGe and GaN chiplets surround the AlGaN/AlN photonic core and connect to micro-LEDs, modulators and detectors through short Ti/Au traces on the sapphire. (b) Cross-section: a flip-chip-bonded chiplet and an AlGaN device share the same sapphire surface and are joined by a planar trace, with no wire bonds.

## 8.A. Sapphire suits chiplet integration

Sapphire is usually treated only as a growth substrate. For integration it has five useful properties: (1) Electrically insulating—Traces need no isolation layers, and there is no substrate leakage or coupling between neighboring lines; (2) Low microwave loss—Sapphire is a classic low-loss microwave substrate, so coplanar transmission lines patterned on it can carry multi-gigahertz drive signals to micro-LEDs and modulators; (3) Flat, hard and planar—Traces run in one metallization step from chiplet pads to device contacts, typically a millimeter or less, which keeps parasitic inductance and capacitance far below those of wire bonds and package leads; (4) Adequate thermal conduction—Sapphire conducts heat roughly thirty times better than glass, and chiplets and LEDs can be heat-sunk through the substrate; (5) Optically transparent—The back side remains free for illumination or light collection under the photonic core, as several of the applications above require.

## 8.B. Chiplet types and their roles

Five chiplet types (Table III) cover the applications in this paper. Each is a small, known-good die from a mature foundry process, chosen for what it does best.

**TABLE III.** Chiplet types, technologies and roles.

| Chiplet | Technology | Connects to | Function | Applications |
| --- | --- | --- | --- | --- |
| Micro-LED driver | CMOS | UV-C, UV-B and UV-A micro-LED arrays | Current DACs; pulsed and GHz modulation | A, B, C, I; sensing photometers |
| Receiver | SiGe BiCMOS or CMOS | AlGaN photodiodes | Transimpedance amplifier; ADC | A, C, H; sensing |
| Photon counter | CMOS | AlGaN avalanche and single-photon detectors | Quenching; time-to-digital conversion; time gating | G; time-gated luminescence |
| High-voltage driver | GaN HEMT | AlN electro-optic modulators | Tens-of-volts RF and DC drive | A, E, G |
| Controller | CMOS MCU or DSP with radio | All other chiplets | Servo loops; calibration; data link | All |

There is a monolithic option for the power electronics, and not every circuit must be a separate chiplet. AlGaN/GaN high-electron-mobility transistors (HEMTs) grow in the same III-nitride materials system as the LEDs and detectors, and monolithic LED–photodiode integration [34], HEMT-on-LED integration [35], and the integration of HEMTs, LEDs and dual-wavelength photodiodes by selective-area epitaxy [36] have all been reported. A practical split is therefore: monolithic HEMTs for high-voltage and high-current switching right beside the photonic devices, and bonded silicon chiplets for dense logic, data conversion and timing, which III-nitride transistors cannot match.

The optoelectronic process flow proposed here is: (1) Epitaxy and photonics—Grow the AlGaN/AlN stack and fabricate micro-LEDs, waveguides, modulators and detectors; (2) Passivation—Deposit a UV-stable dielectric and open device contacts; (3) Metallization—Pattern Ti/Au traces, coplanar lines and bond pads on the sapphire and device contacts in a single step; (4) Chiplet attachment—Place chiplets by flip-chip thermocompression with Au stud or Cu pillar bumps, or by micro-transfer printing [37] for very thin chiplets; (5) Encapsulation—Keep underfill and other polymers out of the UV optical path, and use inorganic or UV-stable materials, because UV-C degrades many organics; (6) Test—Test at wafer level, using the on-chip photodiodes to monitor every LED before the die is diced.

This integration enables: (1) Gigabit UV-C transceivers (application A)—Drivers are within a millimeter of each micro-LED, so link bandwidth is set by the LED rather than by the package; (2) Self-testing water chips (application C)—LED drivers, photodiode receivers and the dose controller beside the flow cell, so the chip itself reports a verified dose; (3) Self-contained sensor chips—Absorption and fluorescence photometers [6], time-gated lanthanide detectors and single-particle cytometers in which the whole instrument, from light source to digital output, is one sapphire die; (4) Compact UV clocks (application G)—Servo electronics and comb readout on the same die as the optics.

However, at the same time there are the following challenges: (1) Heat—UV-C LEDs convert most of their input power to heat, and drivers add more; thermal design must keep LED junctions and chiplets within limits; (2) Stray UV—CMOS chiplets must be shielded from UV-C, which can damage oxides and packaging materials; (3) Thermal-expansion mismatch—Silicon expands less than sapphire with temperature, which stresses the bumps; small chiplets reduce this strain, which favors the tiny chiplets proposed here; (4) Known-good die and yield—Each chiplet must be tested before bonding, and rework on a finished photonic die is difficult.

## 9. APPLICATION RISKS AND CAVEATS

Every application here rests on the assumption that low-loss UV waveguides are achieved; the Appendix proposes a materials route toward that goal for wavelengths below 300 nm. Table IV summarizes the main risks.

**TABLE IV.** Application risks and caveats.

| Risk | Applications affected | Note |
| --- | --- | --- |
| Competing UV platforms improve | D, G | Alumina and hafnia-alumina guides already reach the UV [7], [8]; AlGaN must win on integration of sources, detectors and nonlinear functions, not on loss alone |
| Weak electro-optic effect | A, E, G | Modulators may be long or resonant; heterogeneous lithium niobate may compete [19] |

| Risk | Applications affected | Note |
| --- | --- | --- |
| UV-C photodamage and ageing | A, B, C, I, J | High photon energy degrades packaging, polymers and adhesives |
| Eye and skin safety limits | A, B, I | Emission must stay within exposure limits, especially in occupied rooms |
| Short range of UV-C links | A | Atmospheric absorption limits distance; the advantage is covertness, not reach |
| Speculative items | E, F, J | These are extrapolations from physics; none has an AlGaN PIC demonstration |

## 10. CONCLUSIONS

AlGaN on c-plane sapphire is, to our knowledge, the only material platform that can emit, guide, modulate, wavelength-convert and detect light on one chip from about 210 to 400 nm. Assuming that low-loss UV waveguides are achieved, for example on thin annealed AlN templates, this paper has identified ten applications in communications, computing, timing and other areas. The platform is decisive in three of them: solar-blind non-line-of-sight UV-C networking, self-testing point-of-use water treatment, and chip-scale UV optical clocks. UV-C networking and water treatment are the nearest to demonstration, and the clock is the largest long-range prize. After waveguide loss, the most valuable next investment is the waveguide-coupled UV photon detector, which nearly every application needs. Electronic chiplets bonded to the sapphire, together with monolithic GaN HEMTs, offer a practical route to complete optoelectronic microsystems on a single die.

## APPENDIX: THE ANNEALED AlN TEMPLATE APPROACH

To promote low-loss AlN waveguiding at wavelengths less than 300 nm, and to facilitate monolithic growth of AlGaN devices, we are proposing that a thin, annealed AlN template should be formed first on the sapphire substrate. The suggested procedure is to sputter a 300-nm film of AlN upon the sapphire; and, after that to anneal two wafers (AlN to AlN, face to face) at a temperature of 1700 °C. This template can be thin because high-temperature annealing, not thickness, now sets its crystal quality. The Ferdinand-Braun-Institut reports threading dislocation densities (TDDs) of about $4–5 \times 10^8$ $cm^{-2}$ from annealing sputtered AlN layers thinner than 1 µm at about 1700 °C, which drives dislocations to move and annihilate; their study used 350 nm and 450 nm layers, annealed face-to-face [38]. That is below the $10^9$ $cm^{-2}$ they cite as the requirement for high-performance AlGaN optoelectronics [38].

A TDD comparable to this, about $4–5 \times 10^8$ $cm^{-2}$, is therefore expected here, and possibly lower with a second anneal, which has reached $2.5 \times 10^8$ $cm^{-2}$ [39]. With high-temperature annealing, epitaxial lateral overgrowth and thick AlN are no longer strictly necessary [39]. A constraint is that the annealing time or temperature must stay low enough to avoid deforming the AlN/sapphire interface [39]. The annealing method does not, however, give the very high quality of bulk AlN grown by physical vapor transport, where the dislocation density can be as low as about $2 \times 10^3$ $cm^{-2}$ [40], more than $10^5$ times fewer dislocations.

The motivation here for creating thin, ridge-type AlN waveguides is that AlN's refractive index is higher than sapphire's. A thick continuous AlN template under an AlN ridge forms a high-index slab that pulls the guided mode down and sideways; a thin template keeps the mode in the ridge and lets sapphire act as the low-index lower cladding. For the simplest passive circuits, the annealed film itself can be the guiding layer, etched into ridges.

Film thickness matters in the UV-C. A simple slab-waveguide estimate, taking indices of about 2.30 for AlN, 1.83 for the sapphire below and 1.50 for an $SiO_2$ upper cladding, gives three vertical TE modes at 266 nm for a 300-nm AlN layer, two for 150–200 nm, and one for about 100 nm. The 300-nm annealed film therefore suits UV-A and UV-B circuits, whereas single-mode UV-C waveguides call for thinning the annealed film to about 100 nm after annealing, or for shallow-etched rib guides. The recommended “recipe” for the above applications is to create one thin annealed template across the whole wafer for waveguides, LEDs and HEMTs, with locally thicker regrown or laterally overgrown AlN only under single-photon avalanche diodes (SPADs) and future UV-C laser diodes, the two devices most sensitive to dislocations.

The recommended process starts from c-plane (0001) sapphire, and the annealed AlN film is wurtzite with its c-axis perpendicular to the wafer, so its surface is also the (0001) c-plane. The exposed top-surface of the AlN film is Al-polar, which is standard for AlGaN LED and HEMT growth. Regarding waveguide-on-template, TE modes (electric field in the plane of the wafer) see the ordinary index, and TM modes (field vertical) see the extraordinary index. Both directions in the plane are equivalent, so a ring or bend sees no in-plane birefringence. For the electro-optic effect, AlN's strongest coefficient, $r_{33}$, needs both the optical field and the applied field along the c-axis. On c-plane AlN that means TM-polarized light and electrodes placed above and below the waveguide. TE light with the same vertical field uses the weaker $r_{13}$ coefficient; side electrodes apply an in-plane field, which couples only through the off-diagonal $r_{42} = r_{51}$ coefficient and mainly rotates the polarization. For $\chi(2)$ conversion, the same choice applies. TM modes reach the large $d_{33}$ coefficient for frequency conversion and photon-pair generation.

The annealed film is not single-polarity throughout: the AlN within roughly the first ten to several tens of nanometers above the sapphire is N-polar, and it inverts to Al-polar above that [41]. The inversion has little effect on crystal quality or stress, but a two-dimensional electron gas has been predicted at the inversion interface [41]; it could add optical loss or leakage under electrodes and should be checked on the first test wafers.